\documentclass[aps,prl,reprint,amsmath,amssymb,longbibliography,floatfix]{revtex4-2}
\usepackage[T1]{fontenc}
\usepackage[utf8]{inputenc}
\usepackage{lmodern,graphicx,booktabs,microtype}
\usepackage[hidelinks]{hyperref}
\hypersetup{pdftitle={Arrow of Time beyond Additive Pair Statistics},pdfauthor={R. N. Costa Filho}}
\newcommand{\E}{\mathbb E}\newcommand{\eps}{\epsilon}
\newcommand{\dd}{\mathrm d}
\DeclareMathOperator{\Cov}{Cov}\DeclareMathOperator{\Var}{Var}
\begin{document}
\title{Arrow of Time beyond Additive Pair Statistics}
\author{R. N. Costa Filho}
\affiliation{Departamento de F\'isica, Universidade Federal do Cear\'a, Campus do Pici, Bloco 922, 60455-760 Fortaleza, Cear\'a, Brazil}
\begin{abstract}
An exactly Ornstein-Uhlenbeck record can acquire memory and a time arrow invisible to covariance at first order. For a partially observed two-bath diffusion, we construct a three-time observable that recovers all local cubic information missed by additive pair statistics. Its response excludes regular scalar Markov perturbations at almost every lag. Cubic coupling is the lowest polynomial force order that permits this deficit on a symmetric triple. The missing fraction survives near equilibrium, and independent simulations resolve a finite-amplitude advantage.
\end{abstract}

\maketitle
Hidden degrees of freedom can exchange heat while an observed coordinate has exactly the law of an Ornstein--Uhlenbeck (OU) process. Such a scalar Gaussian record is reversible \cite{weiss1975,lucente2022}; its covariance carries no temporal asymmetry despite the hidden heat flow. A nonlinear perturbation can make the record irreversible \cite{pomeau1982,lucente2023,nogare2026}. We show that its first response can also require memory, even when the covariance is unchanged to first order. The missing information is carried by an explicitly constructed three-time observable.

Averages of nonlinear pair functions are widely used to detect temporal asymmetry. Knowing that pairs need not determine a triple does not specify how much arrow-of-time information such averages lose, or which measurement recovers it. Here we solve this optimization exactly for the cubic response of a partially observed two-bath diffusion. On a fixed triple, one covariance-calibrated observable $B_3$ completes the entire additive pair class. At an exactly OU reference, its response additionally rules out regular scalar sampled-Markov perturbations at almost every lag. This provides both an observable to measure and a constraint on reduced dynamics.

Previous work infers dissipation from partial trajectories \cite{roldan2010,martinez2019,skinner2021}. Cheng \textit{et al.}\ \cite{cheng2026} construct increasing dissipation bounds from multitime products of normalized state observables, with saturation for finite-state dynamics under state-distinguishability and dense-observation conditions. Their hierarchy does not give the orthogonal complement of additive pair functions on a fixed record. We identify that complement, its exact information, and its dynamical excitation. In an independent finite-amplitude test, adding $B_3$ improves the squared signal-to-noise rate of fitted pair filters; the approximate $95\%$ gain set has lower endpoint $14.1$ and no finite upper endpoint.

\textit{Information missed by additive pairs.}
Let $\boldsymbol X=(x_0,x_\tau,x_{2\tau})$, $\tau>0$, have a centered nonsingular stationary Gaussian reference law $P_0$, with covariance $\Sigma$. Reversal acts as $\mathsf R\boldsymbol X=(X_2,X_1,X_0)$. The score $S$ describes the first-order change in log density under a regular perturbation; write $S^-=(S-S\circ\mathsf R)/2$ and $I_3^-=\E_0[(S^-)^2]$. More precisely, quadratic-mean differentiability gives $H^2(p_\eps,p_\eps\circ\mathsf R)=\eps^2I_3^-+o(\eps^2)$, where $H^2(p,q)=\int(\sqrt p-\sqrt q)^2$ (Sec.~S5). Thus $I_3^-$ measures local distinguishability of forward and reversed triples.

Define the class and its accessible information by
\begin{align}
 \mathcal A^-&=\Bigl\{F=\sum_{i<j}f_{ij}(X_i,X_j):\nonumber\\
 &\qquad f_{ij}\in L^2(P_{0,ij}),\ F\circ\mathsf R=-F\Bigr\},\nonumber\\
 I_{\mathcal A}^-&=\sup_{F\in\mathcal A^-,\,\Var_0F>0}
 \frac{\langle F,S^-\rangle_0^2}{\Var_0F}.
 \label{eq:pairclass}
\end{align}
Here $0\le i<j\le2$. For observables with score-represented mean derivatives, this is the optimal squared local response-to-noise ratio \cite{dechant2020}. The restriction is additivity: joint nonlinear processing of several pairs may reconstruct a triple and lies outside this class.

Suppose the score is in the fourth Gaussian chaos, the space of homogeneous fourth-order Wick polynomials. The cubic model below satisfies this condition. Set $\boldsymbol R=\Sigma^{-1}\boldsymbol X$ and use reference Wick ordering. Then
\begin{align}
 B_3&=:R_0^2R_1R_2:-:R_0R_1R_2^2:,\nonumber\\
 \E_0[B_3\mid X_i,X_j]&=0\quad(i\ne j).
 \label{eq:B}
\end{align}
This antisymmetric observable is orthogonal to every square-integrable pair function. It spans the one-dimensional complement of the five pair directions in the six-dimensional antisymmetric fourth chaos. Consequently,
\begin{align}
 S^-&=\Pi_{\mathcal A^-}S^-+\frac{\mu_B}{V_B}B_3,\nonumber\\
 I_3^- - I_{\mathcal A}^-&=\frac{\mu_B^2}{V_B},
 \label{eq:gap}
\end{align}
where $\mu_B=\partial_{\eps+}\E_\eps B_3|_0$ and $V_B=\Var_0B_3$. The projection is onto the fourth-chaos pair subspace; other chaos orders cannot improve the optimum. The End Matter gives the proof and the polynomial formula for evaluating $B_3$ from three measurements. Its form and variance require only $\Sigma$; its optimal score coefficient additionally requires $\mu_B$.

\textit{Two-bath diffusion and cubic response.}
With mobility and Boltzmann constant equal to unity, consider
\begin{align}
 \dd x_t&=[-kx_t-h_\eps(r_t)]\dd t+\sqrt{2T_1}\dd W_{1,t},\nonumber\\
 \dd y_t&=[-ky_t+h_\eps(r_t)]\dd t+\sqrt{2T_2}\dd W_{2,t},
 \label{eq:model}
\end{align}
where $r=x-y$, all parameters are positive, and the noises are independent. Only $x$ is observed. Set $b=k+2g$, $\Theta=T_1+T_2$, $\Delta_T=T_1-T_2$, $v=\Theta/b$, and
\begin{equation}
 h_\eps(r)=gr+\eps H_3(r;v),\qquad H_3(r;v)=r^3-3vr.
 \label{eq:force}
\end{equation}
The potential correction is $\eps H_4(r;v)/4$. For sufficiently small $\eps\ge0$ the restoring drift remains globally strongly monotone; derivatives are taken from this confining side.

At the reference, the common coordinate $s=(x+y)/2$ and relative coordinate $r$ relax at rates $k$ and $b$. Their noises are correlated when $T_1\ne T_2$. The observed $x=s+r/2$ mixes both modes, whereas the nonlinear force acts only on $r$. Its reference covariance is
\begin{equation}
 \begin{aligned}
 C_x(t)={}&\left[\frac{\Theta}{4k}+\frac{\Delta_T}{2(k+b)}\right]e^{-k|t|}\\
 &+\left[\frac{v}{4}+\frac{\Delta_T}{2(k+b)}\right]e^{-b|t|}.
 \end{aligned}
 \label{eq:covariance}
\end{equation}
The scalar Gaussian record is reversible for every temperature contrast, including exact cancellation of one exponential.

Stationary response connects force order to statistical order. For a Gaussian reference restoring drift $Az$ and polynomial tangent force $f$, common-noise coupling from the infinite past gives
\begin{equation}
 V_t=\left.\partial_{\eps+}Z_t^\eps\right|_0
 =-\int_{-\infty}^{t}e^{-A(t-u)}f(Z_u^0)\dd u.
 \label{eq:tangent}
\end{equation}
Uniform contraction and polynomial moment bounds justify this limit, including the change of stationary law (Supplemental Material \cite{supplement}, Sec.~S1). If $f$ is in Gaussian chaos $n$, so is $V$; differentiating a degree-$m$ Wick mean pairs chaos $m-1$ with chaos $n$. Gaussian orthogonality \cite{ito1951,lee1965} therefore permits response only at $m=n+1$. An independent thermal Gaussian component ensures quadratic-mean differentiability of the finite observed record (Sec.~S2). For Eq.~\eqref{eq:force}, the entire score is fourth order and $\Sigma_\eps=\Sigma+o(\eps)$. The monomial perturbation $\eps r^3$ has the same antisymmetric fourth-order response: its additional linear sector changes only a reversible Gaussian covariance.

Cubic coupling is the lowest polynomial force order that permits this local deficit on a reflection-symmetric triple. Admissible quadratic perturbations give scores of degree at most three, whose antisymmetric part is fully captured by pairs (Sec.~S6).

\begin{figure*}[t]
 \centering\includegraphics[width=\textwidth]{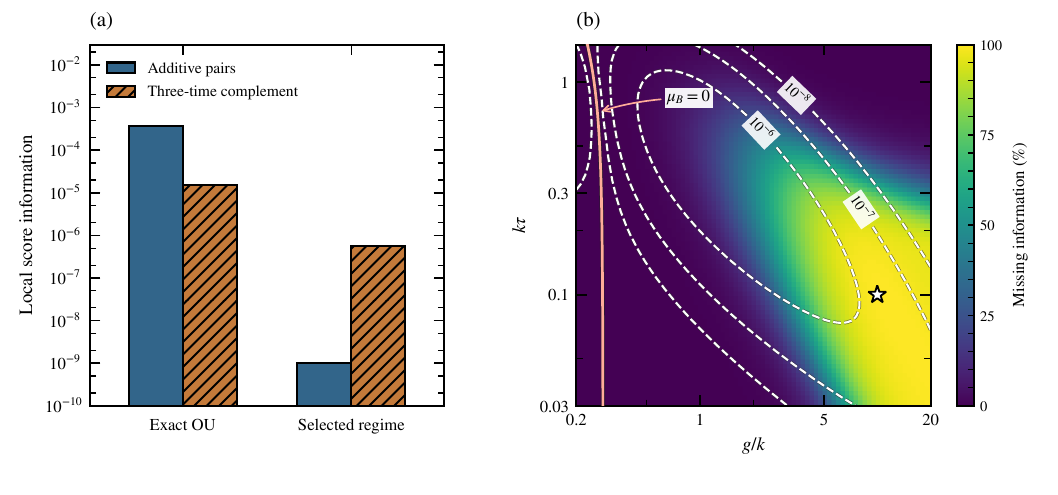}
 \caption{Local time-arrow information beyond additive pairs. (a) Information carried by additive pairs (blue bars) and their three-time complement (orange hatched bars). The missing fractions are $4.06\%$ at the exact OU reference and $99.82\%$ at the selected point. Both use $k=v=1$: the OU point has $g=1$, $(T_1,T_2)=(0.5,2.5)$, $\tau=\log2$; the selected point has $g=10$, $(T_1,T_2)=(6.3,14.7)$, $\tau=0.1$. (b) Missing fraction $100(I_3^- - I_{\mathcal A}^-)/I_3^-$ at fixed contrast $(T_1-T_2)/(T_1+T_2)=-0.4$, with $k=v=1$, $T_1=0.3(1+2g)$ and $T_2=0.7(1+2g)$. The star marks the point selected by a finite exploratory search. Dashed contours show absolute gaps $10^{-8},10^{-7},10^{-6}$; the coral curve marks $\mu_B=0$. Large relative loss need not imply a large absolute signal. Plots were generated with Python/Matplotlib code prepared with ChatGPT/Codex assistance.}
 \label{fig:depth}
\end{figure*}

\textit{Memory generated at an exactly OU reference.}
Take $k=g=v=1$, $(T_1,T_2)=(1/2,5/2)$. Equation~\eqref{eq:covariance} reduces to $C_x(t)=e^{-|t|}/2$: the entire reference scalar law is exactly stationary OU. At $\tau=\log2$, stationary response gives $\mu_B=351/5120\ne0$. The triple contains $I_3^-=3.82\times10^{-4}$, with gap $1.55\times10^{-5}$, or $4.1\%$. Exact rational certificates appear in the End Matter.

A regular scalar Markov family through this reference would factor its triple density into two adjacent pair densities divided by the middle marginal. Its score would therefore be additive in pairs, forcing zero $B_3$ response. The nonzero cubic response excludes such a description at first order; the assumptions and proof are in the End Matter. At these fixed OU parameters, $\mu_B(\tau)$ is analytic and nonzero at $\log2$, so the obstruction holds except at possible isolated positive lags. Covariance fitting alone misses this onset of memory because its first derivative vanishes.

More generally, $\mu_B$ and $V_B>0$ are real-analytic on the positive parameter domain. The exact nonzero certificate makes the gap positive outside a measure-zero set \cite{mityagin2020}, as proved in Sec.~S4. The geometric complement thus corresponds to a dynamically excited response, not merely an available polynomial direction.

\textit{Temporal depth.}
The number of times per additive term is a separate design choice from nonlinearity. For $N$ Gaussian observations, let $\mathcal A_d^{(m)}$ denote degree-$m$ components of additive functions of at most $d$ original coordinates. Dual Wick biorthogonality gives
\begin{equation}
 \begin{aligned}
 (\mathcal A_d^{(m)})^\perp\cap\mathcal H_m
 =\operatorname{span}\{\,&:R^\alpha:\ :\ |\alpha|=m,\\
 &|\operatorname{supp}\alpha|>d\}.
 \end{aligned}
 \label{eq:depthbound}
\end{equation}
A degree-$m$ score needs at most $m$ times per term, irrespective of their separation. The cubic upper bound of four is generically attained for five equally spaced observations; Sec.~S6 gives an exact certificate. The sampled-Markov obstruction complements work on hidden-variable memory \cite{bianucci2024}; the fixed-record decomposition differs from asymptotic multitime reductions in renewal processes \cite{bianucci2026}.

\textit{Absolute scale and dissipation.}
At the selected point in Fig.~\ref{fig:depth}(b), $g=10$, $\tau=0.1$, and $(T_1,T_2)=(6.3,14.7)$, pairs miss $99.8\%$ of the triple information. Yet the absolute gap, $5.60\times10^{-7}$, is about $28$ times smaller than at the OU point. Both use $H_3(r;1)$ and $1/k=1$. Here $1/b<\tau<1/k$, but rates alone do not set the deficit: reversing the temperature contrast at fixed rates and lag reduces the fraction to $39.8\%$ (Sec.~S4).

For the triple divergence $D_3=D(p_\eps\|p_\eps\circ\mathsf R)$ and full entropy-production rate $\sigma_\eps$, reversal symmetry and data processing give \cite{roldan2010,raux2026}
\begin{align}
 2H^2(p_\eps,p_\eps\circ\mathsf R)&\le D_3\le2\tau\sigma_\eps,\nonumber\\
 \sigma_\eps&\ge\frac{\eps^2}{\tau}
 \left(I_{\mathcal A}^-+\frac{\mu_B^2}{V_B}\right)+o(\eps^2).
 \label{eq:entropy}
\end{align}
Section~S5 proves the bound; at the OU point the recovered direction adds only $2.23\times10^{-5}\eps^2$ per unit time to leading order, against $\sigma_0=0.8$. This weak dissipation bound locates the information loss thermodynamically; the main result is the exact measurement limit.

Near equilibrium, at fixed $\Theta,k,g,\tau$, write $\mu_B=\chi_B\Delta_T+O(\Delta_T^2)$ and $I_3^-=\beta_3\Delta_T^2+O(\Delta_T^3)$. When $\beta_3>0$, the missing fraction tends to $\chi_B^2/(V_{\rm eq}\beta_3)$. It is $3.1\%$ at $k=g=v=1$, $\tau=\log2$, and reaches $81.1\%$ on the finite map in Sec.~S7. At the former point, the gap coefficient divided by $\sigma_0$ tends to $9.08\times10^{-5}$ in the stated units. A relative deficit survives even as all local arrow information vanishes.

\textit{Finite-amplitude measurement.}
Overlapping windows have correlated noise. For a finite feature vector $\boldsymbol\varphi(n)$ define
\begin{equation}
 K=\sum_{j\in\mathbb Z}\Cov_0[\boldsymbol\varphi(0),\boldsymbol\varphi(j)],
 \qquad \mathcal E=\frac{\boldsymbol\mu^{\mathsf T}K^+\boldsymbol\mu}{\tau}.
 \label{eq:eff}
\end{equation}
Under summable covariances and $\boldsymbol\mu\in\operatorname{Ran}K$, the optimal local squared SNR grows as $t_{\rm obs}\eps^2\mathcal E$. Adding $B_3$ to twenty specified pair lags raises this rate by a factor $197$ at the selected point, but only $1.027$ at $k=g=1$, $(T_1,T_2)=(2,1)$, $\tau=0.5$. Uniform contraction ensures persistence of a strict advantage at sufficiently small positive amplitudes (Sec.~S4).

Separately, at $\eps=1$, we fit both finite families on nonlinear trajectories and freeze their coefficients before an independent test. Each sample totals $6.4\times10^7$ time units. The test rates are $2.61\times10^{-8}$ and $2.64\times10^{-6}$; their difference is $D=2.61\times10^{-6}$ with $95\%$ interval $[1.82,3.45]\times10^{-6}$. The approximate ratio confidence set is $[14.1,\infty)$ because the pair signal is compatible with zero. Reference-designed combined coefficients, without nonlinear fitting, yield $J=3.02\times10^{-6}$ on the same test. Step refinement and block regrouping support the difference (Sec.~S8).

All null controls and the diagnostic replication are reported in Sec.~S8. These tests compare frozen filters in two finite spans, conditional on training. The long acquisition is material: for $1/k=1$--$10$ ms, the test alone corresponds to about $18$--$178$ cumulative hours, not a predicted minimum detection time.

Consistent same-record covariance calibration preserves the leading fluctuations of $B_3$ at the Gaussian reference (Sec.~S4). Capacitively coupled resistors \cite{ciliberto2013} provide context for the harmonic model, with charge reconstruction from both calibrated voltages (Sec.~S9).

The exact complement supplies a concrete measurement rule: for this cubic response, adding one three-time statistic recovers all local information missed by additive pairs on the triple. Its nonzero response at an exactly OU reference also detects the failure of a regular scalar Markov reduction. Both conclusions concern information that covariance calibration alone cannot reveal.

\textit{Data availability.} The numerical data and code supporting this study have not been deposited in a public repository. They are available from the author upon reasonable request.

\begin{acknowledgments}
The author acknowledges financial support from CNPq (Brazil), Grant No.~309908/2022-1.
\end{acknowledgments}

\textit{AI Use Disclosure.} The author formulated the research problem, directed the analyses, and reviewed the derivations. OpenAI's ChatGPT/Codex, using GPT-6 Astra, assisted with derivations, numerical code, figure preparation, drafting, and critical revision. Perplexity Computer, using Anthropic's Claude Opus 5.5, provided additional critical analyses. Computational validation included exact rational calculations, comparisons between alternative implementations, and simulations evaluated on independent test data, as documented in the Supplemental Material. The author retains full responsibility for the manuscript's content.

\clearpage
\section*{End Matter}
\setcounter{equation}{0}
\renewcommand{\theequation}{A\arabic{equation}}
\renewcommand{\theHequation}{end.\arabic{equation}}

\textit{Proposition: the exact three-time complement.}
Let $P_0$ be a centered nonsingular stationary Gaussian law on $(X_0,X_1,X_2)$ with equally spaced times, and let $S\in\mathcal H_4$ be a right-sided quadratic-mean score. Assume the polynomial response identity $\partial_{\eps+}\E_\eps B_3|_0=\E_0[B_3S]$. For the class in Eq.~\eqref{eq:pairclass}, $B_3$ spans the entire orthogonal complement of additive pairs in the antisymmetric fourth chaos and Eq.~\eqref{eq:gap} holds. These assumptions are established for the two-bath perturbation in Secs.~S1--S2.

Write the precision matrix and dual coordinates as
\begin{equation}
 M=\Sigma^{-1}=\begin{pmatrix}a&u&c\\u&d&u\\c&u&a\end{pmatrix},
 \qquad \boldsymbol R=M\boldsymbol X.
 \label{eq:em-precision}
\end{equation}
The directly evaluable witness and its variance are
\begin{align}
 B_3&=(R_0-R_2)\{R_0R_1R_2+(a-2c)R_1\nonumber\\
 &\hspace{36mm}-u(R_0+R_2)\},\label{eq:em-polynomial}\\
 V_B&=4(a-c)\{d(a^2-ac+c^2)+u^2(a+c)\}>0.
 \label{eq:em-variance}
\end{align}

\textit{Proof.}
The identity $M\Sigma=I$ gives $\E_0[R_iX_j]=\delta_{ij}$. Conditional Gaussian expectation of a homogeneous Wick product projects each first-chaos factor onto the conditioned Gaussian subspace. Given any pair $(X_i,X_j)$, the remaining dual factor projects to zero. Every monomial in $B_3$ contains all three dual factors, proving Eq.~\eqref{eq:B} and orthogonality to arbitrary square-integrable pair functions.

There are fifteen degree-four Wick monomials in three variables. Reversal fixes three multiindices, $(0,4,0)$, $(1,2,1)$, and $(2,0,2)$, and exchanges twelve in six pairs. The antisymmetric sector has dimension six. Of the twelve primal monomials supported on at most two coordinates, two are fixed by reversal, leaving five antisymmetric pair directions. Their linear independence follows from nonsingular $\Sigma$. Conditional expectation preserves chaos order, so fourth-chaos projections of arbitrary pair functions occupy exactly this subspace. Hence the nonzero $B_3$ spans its one-dimensional complement. Projections into other orders have zero score inner product and add nonnegative variance; they cannot increase Eq.~\eqref{eq:pairclass}.

To evaluate the variance, set $P=(R_0-R_2)/\sqrt2$, $A=(R_0+R_2)/\sqrt2$, and $Q=R_1$. The variable $P$ is independent of $(A,Q)$, their variances are $a-c,a+c,d$, and $\Cov(A,Q)=\sqrt2u$. Thus
\begin{equation}
 B_3=\frac1{\sqrt2}\bigl[:PQA^2:-:P^3Q:\bigr].
 \label{eq:em-varianceproof}
\end{equation}
The terms have different $P$-chaos orders and are orthogonal. Wick contractions yield $\Var(:QA^2:)=2d(a+c)^2+8u^2(a+c)$ and $\Var(:P^3:)=6(a-c)^3$, giving Eq.~\eqref{eq:em-variance}. Positive definiteness makes it strictly positive. Orthogonal decomposition of $S^-$, together with the response identity, now gives Eq.~\eqref{eq:gap}. This uniqueness is within the antisymmetric fourth chaos, not among all three-time observables.

\textit{Exact dynamical certificate.}
At $k=g=v=1$, $(T_1,T_2)=(1/2,5/2)$ and $\tau=\log2$, the covariance and precision are
\begin{equation}
 \Sigma=\frac18\begin{pmatrix}4&2&1\\2&4&2\\1&2&4\end{pmatrix},\qquad
 M=\frac13\begin{pmatrix}8&-4&0\\-4&10&-4\\0&-4&8\end{pmatrix}.
 \label{eq:em-ou}
\end{equation}
Integrating the stationary response tensor in Sec.~S4 and contracting in rational arithmetic gives
\begin{align}
 \mu_B&=\frac{351}{5120},& V_B&=\frac{8192}{27},\nonumber\\
 I_3^-&=\frac{40965651}{107374182400},&
 I_3^- - I_{\mathcal A}^-&=\frac{3326427}{214748364800}.
 \label{eq:em-exact}
\end{align}
The relative gap is $369603/9103478$. This proves dynamical excitation independently of a small floating-point residual. Analyticity, established by splitting finite exponential response integrals at their covariance branch changes (Sec.~S4), extends positivity to almost every positive parameter tuple. It gives no uniform lower bound on the gap.

\textit{Proposition: obstruction to a regular scalar Markov tangent.}
Fix any lag with $\mu_B\ne0$ at the OU parameters above. No scalar sampled-Markov family with this reference can reproduce the cubic response if its triple and marginals have common support, are right-sided differentiable in quadratic mean, and satisfy the $B_3$ moment-response identity.

\textit{Proof.}
For such a family $q_\eps$, Markov factorization reads
\begin{equation}
 q_\eps(X_0,X_1,X_2)=
 \frac{q_{\eps,01}(X_0,X_1)q_{\eps,12}(X_1,X_2)}{q_{\eps,1}(X_1)}.
 \label{eq:em-markov}
\end{equation}
Quadratic-mean differentiability implies that the scaled log-density ratio converges to its score in $P_0$ probability. Apply this to the triple and each marginal in the logarithm of Eq.~\eqref{eq:em-markov}. Uniqueness of limits in probability gives
\begin{equation}
 S_q=s_{01}+s_{12}-s_1.
 \label{eq:em-markovscore}
\end{equation}
Each marginal score is square-integrable when lifted to the triple. Conditional orthogonality of $B_3$ therefore yields $\E_0[B_3S_q]=0$, and the assumed moment identity forces zero response, contradicting $\mu_B\ne0$.

The required moment identity is a separate assumption: DQM alone does not differentiate an unbounded observable. For the two-bath family, Secs.~S1--S2 establish it by stationary coupling and Gaussian integration by parts.

At the fixed OU parameters the reference law stays exactly OU for every $\tau>0$. Analyticity of $\mu_B(\tau)$ and its nonzero value at $\log2$ imply isolated zeros, with no accumulation inside $(0,\infty)$. The obstruction therefore holds at every positive lag except possible isolated zeros. A zero of this witness does not establish Markov compatibility. The conclusion concerns regular scalar sampled laws; the hidden two-dimensional process remains Markovian.

\end{document}


\maketitle

This supplement supplies regularity, response calculations, temporal efficiency, and numerical validation. The three-time complement and regular scalar Markov obstruction are proved in the main article's End Matter. Throughout, $h_\eps(r)=gr+\eps H_3(r;v)$, $r=x-y$, $b=k+2g$, $\Theta=T_1+T_2$, $\Delta_T=T_1-T_2$, and $v=\Theta/b$, unless another admissible force sector is specified. All rates and temperatures are positive. Derivatives at $\eps=0$ are right-sided on the confining domain; Wick covariances are fixed at the reference. Reference numbers match the main article. The reproduction archive available from the author separates the current analysis from historical campaigns.

\paragraph{AI Use Disclosure.} The author formulated the research problem, directed the analyses, and reviewed the derivations. OpenAI's ChatGPT/Codex, using GPT-6 Astra, assisted with derivations, numerical code, figure preparation, drafting, and critical revision. Perplexity Computer, using Anthropic's Claude Opus 5.5, provided additional critical analyses. Computational validation included exact rational calculations, comparisons between alternative implementations, and simulations evaluated on independent test data, as documented in the Supplemental Material. The author retains full responsibility for the manuscript's content.

\section{Stationary differentiability and force-sector selection}\label{app:general}
For $\dd Z_t^\eps=-F_\eps(Z_t^\eps)\dd t+B_0\dd W_t$, suppose $F_0(z)=Az$ and, uniformly on an admissible neighborhood of zero, the continuous restoring drifts satisfy
\begin{align}
 (z-w)^{\mathsf T}[F_\eps(z)-F_\eps(w)]&\ge\kappa|z-w|^2,\quad\kappa>0,\label{eq:mono}\\
 Q_\eps(z):=[F_\eps(z)-Az]/\eps&\longrightarrow f(z)\quad\text{locally uniformly},\qquad
 |Q_\eps(z)|+|f(z)|\le C(1+|z|^q).\nonumber
\end{align}
Subtracting the additive Brownian path reduces existence to a continuous random drift equation. Strong monotonicity gives pathwise uniqueness. The bound on $Q_\eps$ makes $F_\eps(0)$ uniformly bounded, so monotonicity gives $z^{\mathsf T}F_\eps(z)\ge\kappa|z|^2-|z||F_\eps(0)|\ge(\kappa/2)|z|^2-C_1$. Applying It\^o's formula to stopped $|Z|^{2p}$ and absorbing diffusion terms then gives nonexplosion and uniform moments of every finite order. Synchronous contraction at rate $\kappa$ constructs the unique stationary solution as the limit of solutions started at zero at time $-L$, $L\to\infty$.

Couple these stationary solutions with the same noise. For $\Delta_t=Z_t^\eps-Z_t^0$, contraction and an exact rearrangement around $Az$ yield
\begin{align}
 |\Delta_t|&\le|\eps|\int_{-\infty}^t e^{-\kappa(t-u)}|Q_\eps(Z_u^0)|\dd u,
 \qquad\|\Delta_t\|_p=O(|\eps|),\\
 \Delta_t/\eps&=-\int_{-\infty}^t e^{-A(t-u)}Q_\eps(Z_u^\eps)\dd u
 \longrightarrow V_t:=-\int_{-\infty}^t e^{-A(t-u)}f(Z_u^0)\dd u.
 \label{eq:stationary-tangent}
\end{align}
The second limit holds in every finite $L^p$: local uniform convergence and the moment bounds imply convergence of the integrand in $L^p$, while $\|e^{-At}\|\le e^{-\kappa t}$ supplies domination. Polynomial Taylor expansion then differentiates every fixed polynomial of a finite record, including its stationary-law dependence.

If $f(Z_u^0)$ is pure Gaussian chaos $n$, its deterministic convolution remains in that closed chaos. Differentiating a degree-$m$ Wick polynomial lowers its chaos order by one. Orthogonality therefore permits a mean response only for $m=n+1$. For a conservative realization, take $A=A^{\mathsf T}>0$ and
\begin{equation}
 U_\eps(z)=\tfrac12z^{\mathsf T}Az+\frac{\eps}{n+1}H_{n+1}(a^{\mathsf T}z;v_a),
 \qquad v_a=a^{\mathsf T}Pa,
\end{equation}
where $P$ is the reference state covariance. For odd $n$, $H_{n-1}$ has a finite lower bound, so the Hessian stays positive for sufficiently small $\eps\ge0$. This provides admissible pure Hermite sectors. Polynomial response alone is not a statistical regularity theorem for arbitrary unbounded observables; the finite-record score is established next.

\section{Finite-record quadratic-mean differentiability}\label{app:dqm}
Put $s=(x+y)/2$ and rotate the noises into independent Brownian motions
\begin{equation}
 \dd B=\frac{\sqrt{T_1}\dd W_1-\sqrt{T_2}\dd W_2}{\sqrt\Theta},\qquad
 \dd B^\perp=\frac{\sqrt{T_2}\dd W_1+\sqrt{T_1}\dd W_2}{\sqrt\Theta}.
\end{equation}
Then $\dd r^\eps=-[kr^\eps+2h_\eps(r^\eps)]\dd t+\sqrt{2\Theta}\dd B$ and
\begin{equation}
 \dd s=-ks\dd t+\frac{\Delta_T}{\sqrt{2\Theta}}\dd B
 +\sqrt{\frac{2T_1T_2}{\Theta}}\dd B^\perp.
\end{equation}
The process $s$ is parameter independent. For tangent force $f=\partial_{\eps+}h_\eps|_0$, the observed tangent is $Z_t^{(x)}=-\int_{-\infty}^t e^{-b(t-u)}f(r_u^0)\dd u$. At $N$ fixed distinct times,
\begin{align}
 X^\eps&=m_\eps(B)+U,\qquad
 (m_\eps)_j=\frac{\Delta_T}{\sqrt{2\Theta}}\int_{-\infty}^{t_j}e^{-k(t_j-u)}\dd B_u+\tfrac12r_{t_j}^\eps,\\
 \Sigma_{U,ij}&=\E U_iU_j=\frac{T_1T_2}{k\Theta}e^{-k|t_i-t_j|}.
 \label{eq:smoothing}
\end{align}
Here $U$ is independent of $B$ and its covariance is positive definite. With $Z=(Z_{t_j}^{(x)})_j$, Sec.~S1 gives $\|m_\eps-m_0\|_4=O(\eps)$ and $\|m_\eps-m_0-\eps Z\|_2=o(\eps)$.

Let $\psi=\sqrt{\varphi_{\Sigma_U}}$. Its square-integrable second derivatives give the Gaussian translation estimate
\begin{equation}
 \|\psi(\cdot-a)-\psi+a\cdot\nabla\psi\|_2\le C|a|^2.
\end{equation}
For $a=m_\eps-m_0$, the joint square-root-density remainder after subtracting the tangent is bounded in $L^2(P_B\otimes\dd u)$ by
$C\|a\|_4^2+C\|a-\eps Z\|_2=o(\eps)$.
The experiment $(B,X^\eps)$ is therefore differentiable in quadratic mean (DQM), with score $S_{\rm joint}=Z^{\mathsf T}\Sigma_U^{-1}U$. Marginalization preserves DQM \cite{pollard2012}, giving
\begin{align}
 S(X^0)&=\E[S_{\rm joint}\mid X^0],\qquad
 \int\left(\sqrt{p_\eps}-\sqrt{p_0}-\tfrac\eps2S\sqrt{p_0}\right)^2=o(\eps^2),\\
 \E S^2&\le\E[Z^{\mathsf T}\Sigma_U^{-1}Z]
 \le\|\Sigma_U^{-1}\|_{\rm op}\frac{N}{b^2}\E_0 f(r)^2.
 \label{eq:information-bound}
\end{align}
For every polynomial $\Phi$, integration by parts in the independent Gaussian $U$ gives
$\E[\Phi(X^0)S]=\E[\nabla\Phi(X^0)\cdot Z]=\partial_{\eps+}\E_\eps\Phi|_0$.
This explicitly supplies the moment identity used in the End Matter.

For $f=H_n$, $Z$ belongs to chaos $n$ of $B$, whereas $U$ is an independent first-chaos vector. Their product has order $n+1$ without contractions. Conditional expectation onto the linear Gaussian record preserves that order or annihilates it, so $S\in\mathcal H_{n+1}(X^0)$. The bounded map above extends to $L^2$ tangent-force expansions, whenever an admissible stationary family exists. This proof concerns fixed finite scalar records with positive temperatures. It is not uniform as times coalesce or a temperature vanishes; observing both coordinates would cancel the independent smoothing component.

For the comparison Markov families in the End Matter, a sufficient condition for the separate moment-response identity is
\begin{equation}
 \int(1+|B_3|)\left|\frac{q_\eps-p_0}{\eps}-S_qp_0\right|\dd\boldsymbol X\longrightarrow0.
\end{equation}
The actual two-bath perturbation uses the polynomial coupling and Gaussian integration-by-parts argument above instead of assuming this weighted condition.

\section{The optimal cubic pair statistic}\label{app:pair}
For a stationary Gaussian pair $(X,Y)$, let $q=\E_0X^2=\E_0Y^2$, $C=\E_0XY$, and $|C|<q$. Define
\begin{align}
 g_3&=X^3Y-XY^3,\qquad U_4=:X^3Y:-:XY^3:=g_3-3C(X^2-Y^2),\\
 V_4&=:X^4:-:Y^4:=H_4(X;q)-H_4(Y;q),\qquad
 A^*=U_4-\frac{qC}{q^2+C^2}V_4.
\end{align}
The two antisymmetric fourth-chaos directions are $U_4,V_4$. Stationarity makes $\E_\eps V_4=0$, so $S^-$ is orthogonal to $V_4$. Wick contractions give
\begin{equation}
 \langle U_4,U_4\rangle=12(q^4-C^4),\quad
 \langle V_4,V_4\rangle=48(q^4-C^4),\quad
 \langle U_4,V_4\rangle=48qC(q^2-C^2).
\end{equation}
Hence, with $\mu_{\rm pair}=\partial_{\eps+}\E_\eps g_3|_0$,
\begin{equation}
 S^-_{\rm pair}=\frac{\mu_{\rm pair}}{\Var_0A^*}A^*,\qquad
 \Var_0A^*=\frac{12(q^2-C^2)^3}{q^2+C^2},\qquad
 I^-_{\rm pair}=\frac{\mu_{\rm pair}^2}{\Var_0A^*}.
\end{equation}
Cauchy--Schwarz proves optimality over every square-integrable antisymmetric pair function with score-represented response. If $\mu_{\rm pair}=0$, the entire first-order antisymmetric pair score vanishes.

The improvement over $g_3$ for isolated records is not an improvement in long-time averaging: $g_3-A^*=b_{\rm pair}(X)-b_{\rm pair}(Y)$, where $b_{\rm pair}(z)=3Cz^2+qC H_4(z;q)/(q^2+C^2)$. Integrating this difference over a time interval leaves only endpoint windows of length $\tau$. Their finite second moments make the difference of averages $O_{L^2}(t_{\rm obs}^{-1})$. Thus the two sliding statistics have the same asymptotic variance whenever a central limit theorem holds. Overlapping windows require temporal covariances.

\section{Three-time response, genericity, and temporal efficiency}\label{app:three}
The End Matter proves the three-time geometry and gives the explicit polynomial $B_3$ and variance $V_B$. Here $M=\Sigma^{-1}$ is reserved for the precision matrix. Write $w=\Delta_T/(k+b)$ and $c_{rx}=v/2+w$. The cross-covariance entering stationary response is
\begin{equation}
 \rho(\delta)=\Cov_0(r_u,x_{u+\delta})=
 \begin{cases}we^{-k\delta}+\tfrac v2e^{-b\delta},&\delta\ge0,\\c_{rx}e^{b\delta},&\delta<0.\end{cases}
\end{equation}
For $(i_1,i_2,i_3,i_4)=(i,j,k,l)$, the fourth-moment response tensor is
\begin{equation}
 \mathsf T_{ijkl}=\left.\partial_{\eps+}\E_\eps[:X_iX_jX_kX_l:]\right|_0
 =-6\sum_{a=1}^4\int_0^\infty e^{-bu}
 \prod_{c\ne a}\rho(t_{i_c}-t_{i_a}+u)\dd u.
 \label{eq:tensor}
\end{equation}
The factor $6$ contracts $H_3(r;v)$ with the other three observations. The integral from the infinite past includes the stationary-distribution response. Set $\mathsf T^-_{ijkl}=(\mathsf T_{ijkl}-\mathsf T_{2-i,2-j,2-k,2-l})/2$. Dual contractions give
\begin{equation}
 I_3^-=\frac1{24}\sum_{ijkl,pqrs}\mathsf T^-_{ijkl}M_{ip}M_{jq}M_{kr}M_{ls}\mathsf T^-_{pqrs}.
 \label{eq:tensor-information}
\end{equation}
The difference of the dual contractions at $(0,0,1,2)$ and $(0,1,2,2)$ is $\mu_B$. An alternative implementation whitens the record, constructs an orthonormal fourth-chaos score, and projects onto the five pair directions. It agrees with the contraction calculation. The End Matter reports the exact OU certificate; an equal-temperature calculation gives $\mathsf T^-=0$ in rational arithmetic. For the monomial force $r^3=H_3+3vH_1$, the extra linear force changes only the reversible Gaussian covariance and has zero $B_3$ response. The AI Use Disclosure above specifies the assistance used in derivations and computational implementation; checks include exact arithmetic, alternative response calculations, and the independent tests of Sec.~S8.

\paragraph{Analyticity and generic excitation.}
On $(k,g,T_1,T_2,\tau)\in(0,\infty)^5$, all covariance entries are analytic. Equation~\eqref{eq:smoothing} supplies a strictly positive independent covariance, so $\Sigma$ is nonsingular and $M$ is analytic throughout. Split Eq.~\eqref{eq:tensor} at $u=0,\tau,2\tau$. Each finite-interval term has the form $A e^{cL}F(c,H)$ with analytic coefficients and
\begin{equation}
 F(c,H)=\int_0^H e^{cz}\dd z
 =H\sum_{j\ge0}\frac{(cH)^j}{(j+1)!}.
\end{equation}
This expression remains analytic at coincident rates $c=0$. Tail terms have positive decay rates $b+jk+(3-j)b$, $j=0,\ldots,3$. Thus $\mathsf T$, $\mu_B$, and $V_B>0$ are analytic. The nonzero OU certificate implies that $\mu_B$ has a measure-zero zero set with empty interior \cite{mityagin2020}; the gap is positive on an open dense subset. Restriction to a parameter slice requires its own nonzero certificate, as used for the OU lag statement.

\paragraph{Parameter map and absolute scale.}
The fixed-contrast map uses $k=v=1$, $\Delta_T/\Theta=-0.4$, and an $81\times81$ logarithmic grid on $g\in[0.2,20]$, $\tau\in[0.03,1.5]$. The selected point $(g,\tau)=(10,0.1)$ was chosen by a finite exploratory search, not a global optimization. It has
\begin{equation}
 I_3^-=5.61350345638\times10^{-7},\quad
 I_{\mathcal A}^-=1.00657508260\times10^{-9},\quad
 I_3^- - I_{\mathcal A}^-=5.60343770556\times10^{-7}.
\end{equation}
The missing fraction is $99.8206868\%$; at contrast $+0.4$ with the same rates and lag it is $39.75\%$. The map's covariance condition numbers are below $128$. Selected contractions were repeated at 60-digit precision, while the exact certificate establishes existence without numerical conditioning. Main Fig.~1 includes absolute-gap contours and the zero-response curve.

\paragraph{Overlapping-window covariance and rate.}
For $\boldsymbol\varphi_n$ on a fixed finite sampled window, set
\begin{equation}
 K=\sum_{j\in\mathbb Z}\Cov_0(\boldsymbol\varphi_0,\boldsymbol\varphi_j),\qquad
 \mathcal E=\boldsymbol\mu^{\mathsf T}K^+\boldsymbol\mu/\tau,
 \qquad\boldsymbol\mu=\partial_{\eps+}\E_\eps\boldsymbol\varphi|_0.
 \label{eq:rate}
\end{equation}
For summable covariances and $\boldsymbol\mu\in\operatorname{Ran}K$, optimizing over coefficients gives $\mathrm{SNR}^2\sim t_{\rm obs}\eps^2\mathcal E$ in the local regime. The pair features are $U_j=:x_0^3x_{j\tau}:-:x_0x_{j\tau}^3:$, $j=1,\ldots,20$, and the combined vector adds $B_3$ on $(0,\tau,2\tau)$. Wick contractions evaluate $K$; beyond the largest window, products of exponential covariances have rates $mk+(4-m)b$ and their discrete tails are summed geometrically. At the selected point,
\begin{equation}
 \mathcal E_{\rm p}=2.840521878\times10^{-8},\qquad
 \mathcal E_{\rm b}=5.604475677\times10^{-6},\qquad
 \mathcal E_{\rm b}/\mathcal E_{\rm p}=197.3044\ldots.
\end{equation}
Diagonal standardization gives a covariance condition number about $3798$; whitening and direct contraction agree. The comparison at $k=g=1$, $(T_1,T_2)=(2,1)$, $\tau=0.5$ instead gives a ratio $1.027$. These rates concern the specified finite spans and differ from information in a single triple.

\paragraph{Persistence for small positive amplitudes.}
Choose $0<\eps_0<b/(6v)$. The restoring Jacobian eigenvalues are $k$ and $b+6\eps(r^2-v)$, so contraction is uniform with $\kappa=\min(k,b-6\eps_0v)>0$. For a polynomial window of duration $L$ and $j\tau>L$, replace the state at $L$ by an independent stationary draw and drive its future with the same subsequent noise. The replacement future is independent of the initial window. Contraction and uniform moments then give
\begin{equation}
 |\Cov_\eps(\varphi_{a,0},\varphi_{c,j})|\le C e^{-\kappa(j\tau-L)},
 \qquad0\le\eps\le\eps_0.
\end{equation}
Overlapping terms have uniform moment bounds; negative lags follow by stationarity. Finite-record coupling and dominated convergence imply continuity of $\Gamma(\eps)=\tau\sum_j\Cov_\eps(\boldsymbol\varphi_0,\boldsymbol\varphi_j)$ at zero. For a fixed antisymmetric filter with positive reference variance rate,
\begin{equation}
 J_w(\eps):=\frac{[w^{\mathsf T}\E_\eps\boldsymbol\varphi]^2}{w^{\mathsf T}\Gamma(\eps)w}
 =\eps^2\frac{(w^{\mathsf T}\boldsymbol\mu)^2}{w^{\mathsf T}\Gamma(0)w}+o(\eps^2).
\end{equation}
A strict local rate advantage therefore persists on some interval $0<\eps<\eps_*$, also for finite-span population optima if the reference matrices are positive definite. This supplies existence of $\eps_*$, not its value or a guarantee at $\eps=1$; Sec.~S8 evaluates that amplitude separately.

\paragraph{Covariance calibration.}
Let $C_{\rm cal}$ be positive definite and reversal symmetric, and form $B_{C_{\rm cal}}$ using the End Matter polynomial with $M=C_{\rm cal}^{-1}$. It is antisymmetric, so its mean is zero under any reversible triple law with the required moments. This protects null centering, but only $C_{\rm cal}=\Sigma$ ensures orthogonality to pairs. The pure cubic score also gives $\partial_{\eps+}\Sigma_\eps|_0=0$; without a second derivative the justified remainder is $o(\eps)$.

For same-record calibration, suppose $\widehat\Sigma_N\to\Sigma$ in probability within these matrices and the vector $P(\boldsymbol X_n)$ of degree-two and degree-four monomials satisfies $\sqrt N(\overline P-\E_0P)=O_{P_0}(1)$. Summable Gaussian polynomial covariances imply this tightness at the reference. Write $B_C=c(C)^{\mathsf T}P$. Smooth coefficients and $c(C)^{\mathsf T}\E_0P=0$ for every admissible $C$ give
\begin{equation}
 \sqrt N(\overline B_{\widehat\Sigma_N}-\overline B_\Sigma)
 =[c(\widehat\Sigma_N)-c(\Sigma)]^{\mathsf T}\sqrt N(\overline P-\E_0P)=o_{P_0}(1).
\end{equation}
Thus consistent covariance estimation preserves the oracle limiting fluctuations at the reference without sample splitting. The archive also quantifies imperfect independent-triple calibration through $\eta(C)=\langle B_C,B_\Sigma\rangle_0^2/[\Var_0(B_C)V_B]$, using 300 draws per sample size. This is sensitivity to the missing component, not finite-amplitude temporal efficiency.

\section{Forward--reverse distinguishability and entropy production}\label{app:hellinger}
Reversal is an isometry of the stationary scalar Gaussian reference on a reflection-symmetric grid. Subtracting the DQM expansions for $p_\eps$ and $p_\eps^R=p_\eps\circ\mathsf R$ gives
\begin{equation}
 \sqrt{p_\eps}-\sqrt{p_\eps^R}=\eps S^-\sqrt{p_0}+o_{L^2}(\eps),\qquad
 H^2(p_\eps,p_\eps^R)=\eps^2I_3^-+o(\eps^2).
 \label{eq:hellinger}
\end{equation}
Our convention is $H^2(p,q)=\int(\sqrt p-\sqrt q)^2$, without a factor $1/2$.

An entropy-production lower bound follows without assuming a KL Taylor expansion. Because $\mathsf R$ is a measure-preserving involution, $D(p\|p^R)=D(p^R\|p)$. The scalar inequality $(a-b)\log(a/b)\ge4(\sqrt a-\sqrt b)^2$ for $a,b>0$ implies
\begin{equation}
 D(p\|p^R)=\tfrac12\int(p-p^R)\log(p/p^R)\ge2H^2(p,p^R).
 \label{eq:kl-hellinger}
\end{equation}
For the full stationary overdamped diffusion, with both coordinates even under reversal and the two baths satisfying local detailed balance, the mean forward--reverse path log ratio over $[0,2\tau]$ is the total entropy production $2\tau\sigma_\eps$ \cite{roldan2010}. The stationary system-entropy boundary term has zero mean. Smooth confinement, positive noise strengths, and the polynomial moments above make the heat terms integrable. Sampling the three $x$ coordinates commutes with reversal, so data processing yields
\begin{equation}
 2H^2(p_\eps,p_\eps^R)\le D_3\le
 D(\mathbb P_{\eps,[0,2\tau]}\|\mathbb P^R_{\eps,[0,2\tau]})=2\tau\sigma_\eps.
\end{equation}
Together with Eq.~\eqref{eq:hellinger} and the exact pair decomposition, this proves
\begin{equation}
 \sigma_\eps\ge\frac{\eps^2}{\tau}
 \left(I_{\mathcal A}^-+\frac{\mu_B^2}{V_B}\right)+o(\eps^2).
 \label{eq:entropy-bound}
\end{equation}
It is a lower bound on dissipation, not an equality or a division of dissipation into pair and triple fractions. A KL expansion would require additional logarithmic-tail control beyond DQM. The recovered direction contributes $(\mu_B^2/V_B)/\tau$ to the bound's local coefficient. At the OU point this is $2.23471770844\times10^{-5}$, compared with $I_3^-/\tau=5.50420410414\times10^{-4}$ and $\sigma_0=0.8$. Relative to $\sigma_0$, the extra term is $2.79339713555\times10^{-5}\eps^2$ to leading order. The scalar reference is reversible even though the full reference dissipates, explaining why this bound can be very loose.

\section{Dual Wick geometry and temporal depth}\label{app:hierarchy}
For a nonsingular Gaussian vector of $N$ observations, let $\mathcal A_d$ consist of sums of square-integrable functions of at most $d$ original coordinates. Its degree-$m$ projection is
\begin{equation}
 \mathcal A_d^{(m)}=\operatorname{span}\{:X^\alpha:\ :\ |\alpha|=m,\ |\operatorname{supp}\alpha|\le d\}.
\end{equation}
Gaussian conditional expectation preserves degree and projects each first-chaos factor, proving this description also for nonpolynomial summands. For $R=\Sigma^{-1}X$, generating functions and $\E[R_iX_j]=\delta_{ij}$ give biorthogonality,
\begin{equation}
 \E_0[:R^\alpha::X^\beta:]=\alpha!\,\mathbf1_{\alpha=\beta},\qquad
 (\mathcal A_d^{(m)})^\perp\cap\mathcal H_m
 =\operatorname{span}\{:R^\alpha:\ :\ |\alpha|=m,\ |\operatorname{supp}\alpha|>d\}.
 \label{eq:dual-depth}
\end{equation}
A degree-$m$ score consequently has additive depth at most $\min(m,N)$.

When $t_i+t_{N-1-i}$ is constant, reversal preserves $\Sigma$ and exchanges dual multiindices. Nonfixed indices come in pairs, each supplying one antisymmetric direction. For $N\le m$, the complement of all $(N-1)$-coordinate functions has antisymmetric dimension
\begin{equation}
 \nu^-_{m,N}=\tfrac12\left[\binom{m-1}{N-1}-P_{m,N}\right],\qquad
 P_{m,N}=[z^m]\left(\frac{z^2}{1-z^2}\right)^{\lfloor N/2\rfloor}
 \left(\frac z{1-z}\right)^{N\bmod2}.
\end{equation}
More generally, the number of antisymmetric directions added at support size $d$ is half the difference between $\binom Nd\binom{m-1}{d-1}$ and
\begin{equation}
 F_{N,m,d}=[u^dz^m]\left(1+\frac{u^2z^2}{1-z^2}\right)^{\lfloor N/2\rfloor}
 \left(1+\frac{uz}{1-z}\right)^{N\bmod2}.
\end{equation}
For fourth chaos the cumulative dimensions at depths $1,2,3,4$ are $(1,5,6,6)$ for $N=3$, $(2,10,16,16)$ for $N=4$, and $(2,16,30,32)$ for $N=5$. These are geometric counts; stationarity can make some mean responses vanish. On a non-reflection-symmetric grid, forward and reverse records must use reflected schedules. Equation~\eqref{eq:dual-depth} remains valid, but reversal within one unmatched schedule would introduce a sampling asymmetry.

\paragraph{Minimal polynomial force order on a triple.}
For three equally spaced observations of an even coordinate, Eq.~\eqref{eq:dual-depth} has no full-support multiindex for $m\le2$; at $m=3$ its only one is $(1,1,1)$. The resulting complement $\operatorname{span}\{:R_0R_1R_2:\}$ is symmetric under reversal. Since reversal is an isometry preserving the pair space, every antisymmetric score of degree at most three belongs to that space. At $m=4$, the full-support indices are $(2,1,1),(1,2,1),(1,1,2)$; their antisymmetric complement is exactly $\operatorname{span}\{B_3\}$. Sections~S1--S2 map polynomial tangent forces of degree at most two to scores of degree at most three. Therefore cubic is the lowest polynomial tangent-force degree permitting a local antisymmetric additive-pair deficit in this model, and the nonzero OU certificate attains it. This minimality concerns the local time arrow on the triple, not all forms of memory or higher-order responses.

Admissibility of a quadratic tangent does not require a globally confining purely quadratic force. For example, let
\begin{equation}
 h_\eps(r)=gr+\eps(r^2-v)+c\eps^2r^3,\qquad c>\frac{2}{3b}.
 \label{eq:quadratic-admissible}
\end{equation}
The relative restoring derivative obeys
\begin{equation}
 b+4\eps r+6c\eps^2r^2
 =b-\frac{2}{3c}+6c\left(\eps r+\frac{1}{3c}\right)^2
 \ge b-\frac{2}{3c}>0.
\end{equation}
The full restoring Jacobian also has the eigenvalue $k>0$, and the assumptions of Sec.~S1 hold on a bounded two-sided neighborhood of zero. The $O(\eps^2)$ stabilizer leaves the $H_2$ tangent unchanged, so Sec.~S2 gives a third-chaos score and no antisymmetric pair deficit. The reversal convention matters: for a velocity-like odd variable, physical reversal also flips the signs, and the $(1,1,1)$ direction would instead be antisymmetric.

\paragraph{Exact attainment of depth four.}
For five times $t_j=j\log2$ at the OU parameters, $\Sigma_{ij}=2^{-1-|i-j|}$. The two antisymmetric directions orthogonal to additive three-coordinate functions are
\begin{equation}
 C_1=:R_0R_1R_2R_3:-:R_1R_2R_3R_4:,
 \qquad C_2=:R_0R_1R_2R_4:-:R_0R_2R_3R_4:.
\end{equation}
The dual coordinates can themselves depend on the whole record; depth refers to representations in the original $X$ coordinates. Rational response integrals and Wick contractions give
\begin{equation}
 d_C=\frac{22095}{134217728}\begin{pmatrix}1\\-2\end{pmatrix},\qquad
 G_C=\begin{pmatrix}24320/81&-2560/27\\-2560/27&5120/27\end{pmatrix}.
\end{equation}
Thus
\begin{equation}
 I_5^- - I_{\mathcal A_3}^-=d_C^{\mathsf T}G_C^{-1}d_C
 =\frac{2636220735}{4611686018427387904}=5.71639249608\times10^{-10}>0.
\end{equation}
Depth four is attained despite the absence of a four-coordinate antisymmetric complement on a four-time symmetric record. Splitting response integrals at $0,\tau,\ldots,4\tau$ proves analyticity as in Sec.~S4. The Gram matrix stays positive definite; the nonzero analytic gap is consequently positive outside a measure-zero set on the positive parameter domain. This establishes generic attainment, not a large practical gain.

\section{Near-equilibrium information and the dissipation scale}\label{app:thermo}
Hold $\Theta,k,g,\tau$ fixed and let $\Delta_T\to0$. The equilibrium gradient family is reversible, so its antisymmetric response tensor vanishes. Write $\dot{\mathsf T}^-$ for its contrast derivative at zero and $M_{\rm eq}=\Sigma_{\rm eq}^{-1}$. Analyticity gives
\begin{align}
 \mu_B&=\chi_B\Delta_T+O(\Delta_T^2),\qquad
 \beta_3=\tfrac1{24}\dot{\mathsf T}^-:M_{\rm eq}^{\otimes4}:\dot{\mathsf T}^-,\\
 I_3^-&=\beta_3\Delta_T^2+O(\Delta_T^3),\qquad
 I_3^- - I_{\mathcal A}^-=\frac{\chi_B^2}{V_{\rm eq}}\Delta_T^2+O(\Delta_T^3),\\
 f_{\rm eq}&:=\lim_{\Delta_T\to0}\frac{I_3^- - I_{\mathcal A}^-}{I_3^-}
 =\frac{\chi_B^2}{V_{\rm eq}\beta_3}\quad(\beta_3>0).
\end{align}
Precision derivatives drop out of $\beta_3$ because $\mathsf T^-=0$ at equilibrium. The observed coordinate is not invariant under bath exchange, so cubic remainders need not vanish. At $k=g=v=1$ and $\tau=\log2$, exact contractions yield
\begin{align}
 \chi_B&=\frac{230557952}{21471530745}=0.0107378442058,\\
 V_{\rm eq}&=\frac{35790264467456}{3130549182621}=11.4325833519,\\
 \beta_3&=\frac{376023532041}{1172631865753600}=3.20666308858\times10^{-4},\\
 f_{\rm eq}&=\frac{467199924876864}{14854781779684739}=0.0314511469644.
\end{align}
The gap coefficient is $\chi_B^2/V_{\rm eq}=197099968307427/19543247576005619200=1.00853232064\times10^{-5}$. The pair coefficient is $3.10580985652\times10^{-4}>0$.

The tensor is a cubic polynomial in contrast, so its derivative is recovered exactly in rational arithmetic by $[8(\mathsf T(d_T)-\mathsf T(-d_T))-(\mathsf T(2d_T)-\mathsf T(-2d_T))]/(12d_T)$. The precision derivative in $\chi_B$ contracts with a reversal-symmetric tensor and vanishes. Direct calculations at $\Delta_T=\mp10^{-3}$ give fractions $0.03148105$ and $0.03142128$. A separate $41\times41$ logarithmic map at $k=v=1$ on $g\in[0.2,20]$, $\tau\in[0.03,1.5]$ reaches $f_{\rm eq}=0.810914$ near $(20,0.05395)$. This is a finite-grid maximum. The exact OU example has $\Delta_T=-2$; changing contrast toward equilibrium does not retain the OU cancellation.

\paragraph{Harmonic heat flow.}
For $U_0=k(x^2+y^2)/2+g(x-y)^2/2$, the stationary covariance equations give $\E_0xy=g\Theta/[2k(k+2g)]$ and $(k+g)\E_0x^2-g\E_0xy=T_1$. The heat injected by bath 1 is
\begin{equation}
 J_1=T_1\E_0\partial_x^2U_0-\E_0(\partial_xU_0)^2
 =\frac{g^2\Delta_T}{2(k+g)},\qquad J_2=-J_1,
\end{equation}
so the full harmonic entropy-production rate is
\begin{equation}
 \sigma_0=-J_1/T_1-J_2/T_2
 =\frac{2g^2\Delta_T^2}{(k+g)(\Theta^2-\Delta_T^2)}.
\end{equation}
Therefore
\begin{equation}
 \lim_{\Delta_T\to0}\frac{I_3^- - I_{\mathcal A}^-}{\sigma_0}
 =\frac{(k+g)\Theta^2}{2g^2}\frac{\chi_B^2}{V_{\rm eq}}
 =9.07679088579\times10^{-5}
\end{equation}
at the example above. This compares a finite-record information coefficient with a rate, depends on lag and force units, and is not a dissipation fraction. The actual thermodynamic lower bound is Eq.~\eqref{eq:entropy-bound}. The temperature-contrast expansion here and the force-amplitude expansion are distinct limits.

\section{Finite-amplitude validation with independent test data}\label{app:simulation}
We evaluate $\eps=1$ at $k=v=1$, $g=10$, $(T_1,T_2)=(6.3,14.7)$, and $\tau=0.1$, where strong monotonicity holds. Both feature families use the twenty $U_j$ of Sec.~S4; the combined family adds $B_3$ with its fixed reference covariance. Two current campaigns are distinguished: one validates reference-designed coefficients, and the next uses that driven sample only for training and evaluates fitted coefficients on new independent data. Frozen protocols specify sample sizes, seeds, steps, filters, and primary inference before each validation. Historical pilots and the superseded campaign are excluded: the latter had cross-group seed reuse and an inconclusive comparison. Their data, protocols, seed audit, and earlier report remain in the archive.

\subsection{Integrator, temporal rates, and inference}
A Strang step of duration $\delta t$ composes an exact nonlinear half-flow, an exact joint harmonic step, and another half-flow. The nonlinear flow of duration $u$ is
\begin{equation}
 r\mapsto\frac{r e^{6\eps vu}}{\sqrt{1+\frac{r^2}{3v}(e^{12\eps vu}-1)}},\qquad s\mapsto s.
\end{equation}
The harmonic step sends $(s,r)$ to $(e^{-k\delta t}s+\eta_s,e^{-b\delta t}r+\eta_r)$, with
\begin{equation}
 \Var\eta_s=\frac{\Theta}{4k}(1-e^{-2k\delta t}),\quad
 \Var\eta_r=\frac{\Theta}{b}(1-e^{-2b\delta t}),\quad
 \Cov(\eta_s,\eta_r)=\frac{\Delta_T}{k+b}(1-e^{-(k+b)\delta t}).
\end{equation}
Resolutions $\delta t=1/3200,1/1600,1/800$ share noise within each path: two fine harmonic increments combine as $e^{-A\delta t}\eta_1+\eta_2$, $A=\operatorname{diag}(k,b)$, to give the exact coarse covariance. Nonlinear half-flows use each level's own state. At $\eps=0$, sampled levels coincide to floating-point accuracy; implementation comparisons also reproduce the preceding finest-step simulator to scaled block discrepancies below $2\times10^{-15}$ at $\eps=0,1$.

Each driven campaign has eight independent paths of retained duration $8\times10^6$, totaling $t_{\rm obs}=6.4\times10^7$. Paths discard $100$ time units and initialize the observation window before collection. Base blocks of duration $1000$ store all features, $x^2$, and $r^2$; primary inference groups these within paths into $N=16000$ blocks of duration $B=4000$. Coupled resolutions do not multiply independent exposure. Seeds are distinct across the current training, test, and control groups.

For fixed filters $F_i$, $i=\mathrm p,\mathrm b$, define nonlinear means $m_i$, variance rates $\nu_i=\lim_{t_{\rm obs}\to\infty}t_{\rm obs}\Var(\overline F_i)$, squared-SNR rates $J_i=m_i^2/\nu_i$, and primary difference $D=J_{\rm b}-J_{\rm p}$. With block means $Z_{a,i}$, estimate $\nu_i=B s_i^2$. A paired percentile bootstrap with $10000$ resamples uses the same block indices for both filters and all resolutions, re-estimating means and variances. Its finest-step $95\%$ interval concerns sampling uncertainty. Individual rate sets are obtained by squaring the bootstrap sets for signed standardized means, retaining zero when the signed set crosses it.

For ratios, put $a_i=\widehat m_i/\sqrt{\widehat\nu_i}$. Influence values
\begin{equation}
 \psi_{a,i}=\frac{Z_{a,i}-\widehat m_i}{\sqrt{\widehat\nu_i}}
 -\frac{\widehat m_iB}{2\widehat\nu_i^{3/2}}
 [(Z_{a,i}-\widehat m_i)^2-s_i^2]
\end{equation}
give covariance $V=\widehat{\Cov}(\boldsymbol\psi)/N$ for $(a_{\rm p},a_{\rm b})$. Solve the Fieller inequality \cite{luxburg2009}
\begin{equation}
 (a_{\rm b}-r a_{\rm p})^2\le z_{0.975}^2(V_{\rm bb}-2rV_{\rm pb}+r^2V_{\rm pp})
\end{equation}
and square the resulting signed-ratio set to obtain the gain set. This includes variance-rate estimation and permits an unbounded upper endpoint. The rate difference remains primary.

\subsection{Validation of reference-designed coefficients}\label{app:quantitative}
The reference coefficient vector in either span is
$w=K^{-1}\boldsymbol\mu/\sqrt{\tau\boldsymbol\mu^{\mathsf T}K^{-1}\boldsymbol\mu}$, giving $\tau w^{\mathsf T}Kw=1$. These coefficients were fixed before the current validation; all historical observations are excluded. At the finest resolution,
\begin{equation}
 J_{\rm p}=6.828\times10^{-9},\quad J_{\rm b}=3.698\times10^{-6},\quad
 D=3.691\times10^{-6},\quad \mathrm{CI}_{95\%}(D)=[2.784,4.704]\times10^{-6}.
\end{equation}
The approximate gain set is $[34.3,\infty)$; the pair mean is compatible with zero. The finest-minus-middle change in $D$ is $-4.058\times10^{-9}$, with interval $[-5.637,-2.550]\times10^{-9}$. Its largest absolute endpoint is $0.203\%$ of the primary positive lower limit, below the prespecified one-tenth threshold. Regrouping to durations $1000,8000,16000$ gives $D$ between $3.663$ and $3.865$ in units of $10^{-6}$; all corresponding normal intervals have positive lower endpoints. An eight-path jackknife with Student-$t_7$ critical value gives $[2.342,5.041]\times10^{-6}$. These are empirical dependence and refinement checks, not a certified continuum-error bound.

An independent moment check uses the autonomous relative-coordinate density
$p_\eps(r)\propto\exp\{-[(b-6\eps v)r^2+\eps r^4]/(2\Theta)\}$.
At $\eps=1$, quadrature gives $\E r^2=1.027885293339$, compared with $1.027847846\pm0.000052998$ in this driven sample (one standard error). Its two reversible controls are reported with the remaining groups below.

\subsection{Nonlinear fitting and a new independent test}\label{app:reoptimized}
The driven sample in S8.2 now serves only as training data for a separate comparison. In either finite family $F$, form $\widehat m_F$ and $\widehat\Gamma_F=B\widehat{\Cov}(\boldsymbol Z_F)$ and freeze
\begin{equation}
 \widehat w_F=\frac{\widehat\Gamma_F^{-1}\widehat m_F}
 {\sqrt{\widehat m_F^{\mathsf T}\widehat\Gamma_F^{-1}\widehat m_F}}.
\end{equation}
Both fits use their full prescribed spans, with diagonal standardization, no ridge penalty or feature selection, and no test-based tuning. Standardized condition numbers are $3858.1$ and $3860.2$, passing the fixed eigenvalue-ratio tolerance $10^{-10}$. Training rates $3.224\times10^{-7}$ and $4.019\times10^{-6}$ are optimistic fitted values. A new campaign with the same duration and resolutions supplies every primary test estimate; filters remain fixed within resampling. Inference is conditional on the realized training sample and does not quantify repeated-training variability.

For context, the population finite-span optimum satisfies a Schur-complement identity. If the full mean is $(u,\beta)$ and the positive-definite variance-rate matrix is $\Gamma=\left(\begin{smallmatrix}G&c\\c^{\mathsf T}&v_B\end{smallmatrix}\right)$, subtracting $c^{\mathsf T}G^{-1}\boldsymbol U$ from $B_3$ gives a residual with zero integrated cross-covariance with the pair-filter vector, and
\begin{equation}
 J_{\rm p}^*=u^{\mathsf T}G^{-1}u,\qquad
 J_{\rm b}^*-J_{\rm p}^*=\frac{(\beta-c^{\mathsf T}G^{-1}u)^2}{v_B-c^{\mathsf T}G^{-1}c}.
\end{equation}
This finite-family identity is distinct from static Gaussian conditional orthogonality and does not certify empirical fitting as population optimal.

\begin{center}
\begin{tabular}{lrr}\toprule
Quantity & Estimate & Approximate $95\%$ interval or set\\\midrule
Fitted pair test rate $J_{\rm p}$ & $2.609\times10^{-8}$ & Includes zero\\
Fitted combined test rate $J_{\rm b}$ & $2.641\times10^{-6}$ & See Fig.~\ref{fig:validation}\\
Primary difference $D$ & $2.614\times10^{-6}$ & $[1.820,3.454]\times10^{-6}$\\
Gain $J_{\rm b}/J_{\rm p}$ & $101$ & $[14.1,\infty)$\\
Reference-designed combined rate, same test & $3.022\times10^{-6}$ & Secondary comparison\\\bottomrule
\end{tabular}
\end{center}
The pair mean remains compatible with zero, so the point gain $101$ is poorly determined. The combined test SNR is approximately $13$ at the stated duration. The finest-minus-middle change in $D$ is $-4.521\times10^{-9}$ with interval $[-5.943,-3.192]\times10^{-9}$, whose largest magnitude is $0.327\%$ of the primary lower limit. Block durations $1000,4000,8000,16000$ give $D$ between $2.614$ and $2.643$ in units of $10^{-6}$, with positive normal lower endpoints; the independent-path jackknife gives $[1.797,3.432]\times10^{-6}$. These results support a gain for the two frozen filters, not superiority to every square-integrable pair function.

On the same test trajectories, reference-designed combined coefficients achieve $J=3.022\times10^{-6}$ without nonlinear fitting. The fitted-minus-reference difference is $-3.812\times10^{-7}$ with descriptive paired interval $[-6.392,-1.400]\times10^{-7}$. Theory therefore identifies an effective observable without fitting to nonlinear data; fitting did not improve this combined filter. Training and testing each require $6.4\times10^7$ time units. If $1/k=1$--$10$ ms, each corresponds to $17.8$--$177.8$ cumulative hours, and their sum doubles that exposure. Parallel paths can reduce wall-clock time; this conversion does not estimate a minimum detection time.

\begin{figure}[t]
 \centering\includegraphics[width=0.92\textwidth]{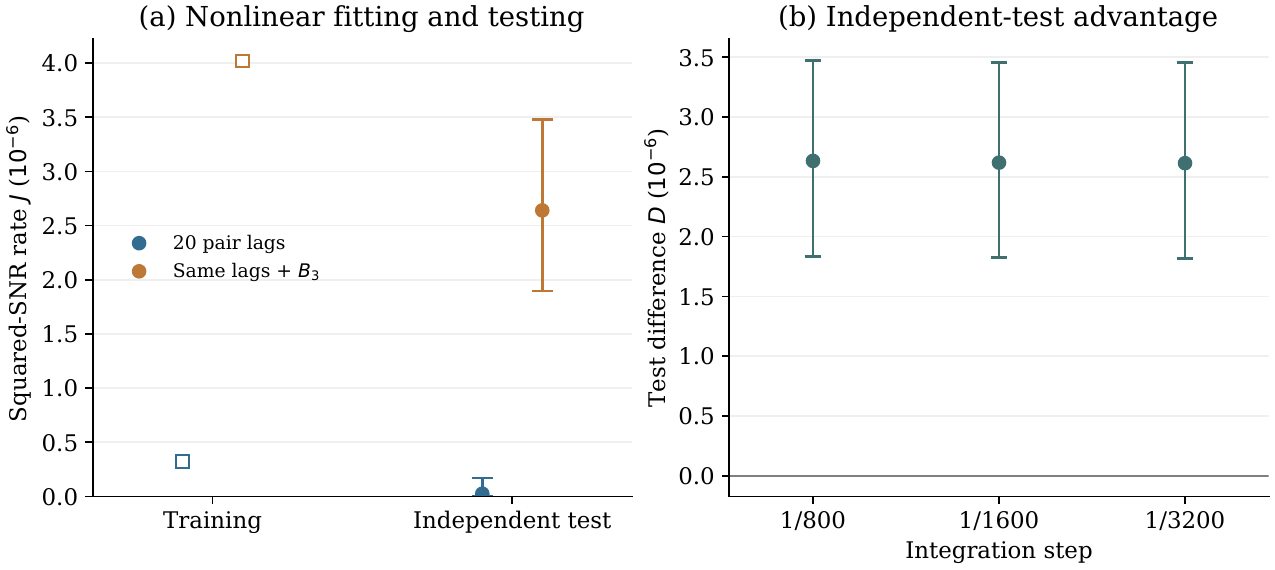}
 \caption{Fitting and independent testing at $\eps=1$. (a) Training and test rates for the twenty-pair family and the same family plus $B_3$. Training rates are optimistic and have no confidence bars; test bars are approximate $95\%$ sets from signed standardized means. (b) Test difference $D$ across coupled integration steps, with paired block-bootstrap intervals. Each training or test sample totals $6.4\times10^7$ time units; coupled resolutions are not independent replicas. Plots were generated with Python/Matplotlib code prepared with ChatGPT/Codex assistance.}
 \label{fig:validation}
\end{figure}

\subsection{Reversible controls, alert, and diagnostic replication}
Each current campaign includes one nonlinear equilibrium group ($T_1=T_2=10.5$, $\eps=1$) and one harmonic group (selected temperatures, $\eps=0$), keeping its tested filters fixed. Each group totals $8\times10^6$ from eight paths. Equilibrium uses the same coupled steps; harmonic trajectories use exact transitions at $\tau=0.1$. The two-filter joint asymptotic zero-mean tests give
\begin{center}
\begin{tabular}{lrr}\toprule
Filters and campaign & Equilibrium $p$ & Harmonic $p$\\\midrule
Reference-designed validation (S8.2) & $0.282$ & $0.672$\\
Fitted-filter independent test (S8.3) & $0.0302$ & $0.400$\\
Post-alert fitted-filter replication & $0.113$ & ---\\\bottomrule
\end{tabular}
\end{center}
There are four prespecified control groups in the two current campaigns and one additional post-alert equilibrium replication. The archive also retains three historical groups (short harmonic, extended harmonic, nonlinear equilibrium), making eight groups overall; historical cross-group seed reuse prevents treating all eight as independent tests. Resolution levels, alternative block groupings, and multiple statistics within a group are not additional independent controls. Multiplicity provides context for an isolated excursion but does not establish its cause.

The fitted-filter equilibrium result passes the frozen $1\%$ criterion but rejects at unadjusted $5\%$. Its combined mean is $(-1.520\pm0.611)\times10^{-3}$, or $-2.49$ standard errors. This is comparable in magnitude to the driven signal. Regrouped joint $p$ values range from $0.0294$ to $0.0334$, and the path-level Student-$t_7$ interval is $[-2.643,-0.396]\times10^{-3}$; the alert is not removed by regrouping or explained by the much smaller measured step change. No path was excluded.

After the alert, one diagnostic replication was frozen and run with eight new equilibrium paths, totaling $8\times10^6$. Its finest-step combined mean is $(0.675\pm0.632)\times10^{-3}$ with joint $p=0.113$. An exploratory inverse-variance combination of the two combined means gives $(-0.460\pm0.439)\times10^{-3}$, compatible with zero (normal $95\%$ interval $[-1.321,0.401]\times10^{-3}$). However, the two means differ by about $2.50$ standard errors. Pooling neither removes the original alert nor diagnoses its origin. The replication is reported as a post-test follow-up, excluded from the primary driven test and its frozen decision rules. These controls assess specified zero-mean implications of reversibility rather than every possible numerical error.

\section{Harmonic circuit context}\label{app:circuit}
Ciliberto \textit{et al.}\ \cite{ciliberto2013} study thermally driven coupled circuit charges. For equal resistances $R_{\rm e}$ and shunt capacitances $C_0$, coupling capacitance $C$, and $\mathcal C=C_0^2+2CC_0$, the rescaling $x=\sqrt{R_{\rm e}/k_{\rm B}}q_1$, $y=\sqrt{R_{\rm e}/k_{\rm B}}q_2$ gives the harmonic model with $k=C_0/(R_{\rm e}\mathcal C)$ and $g=C/(R_{\rm e}\mathcal C)$. In general the measured voltages obey $q_1=(C_1+C)V_1-CV_2$ and $q_2=CV_1-(C_2+C)V_2$. Thus reconstructing this observed charge requires both calibrated voltages; a single voltage defines a different projection. A cubic coupling would need an explicit circuit derivation and calibration. The correspondence supplies harmonic physical context, not an implemented nonlinear experiment with one measured voltage.